\documentclass[twocolumn,amsmath,resetfootnote]{aastex702}
\defcitealias{Yang2021}{\mbox{Paper~I}}

\shorttitle{Photometric corrections for Gaia DR4}
\shortauthors{Yang et al.}

\begin{document}
\title{Magnitude-dependent corrections to Gaia DR4 photometry from Landolt standards}

\author[orcid=0000-0002-9824-0461]{Lin Yang}
\affiliation{Department of Cyber Security, Beijing Electronic Science and Technology Institute, Beijing 100070, People's Republic of China}
\email[show]{yanglin@besti.edu.cn}

\author[orcid=0000-0003-2471-2363]{Haibo Yuan}
\affiliation{Institute for Frontiers in Astronomy and Astrophysics,
Beijing Normal University, Beijing 102206, People's Republic of China}
\affiliation{School of Physics and Astronomy, Beijing Normal University No.19, Xinjiekouwai St, Haidian District, Beijing 100875, People's Republic of China}
\email[show]{yuanhb@bnu.edu.cn}

\author[0000-0003-3535-504X]{Shuai Xu}
\affiliation{Institute for Frontiers in Astronomy and Astrophysics,
Beijing Normal University, Beijing 102206, People's Republic of China}
\affiliation{School of Physics and Astronomy, Beijing Normal University No.19, Xinjiekouwai St, Haidian District, Beijing 100875, People's Republic of China}
\email{}

\author[0000-0002-1259-0517]{Bowen Huang}
\affiliation{National Astronomical Observatories, Chinese Academy of Sciences, Chaoyang District, Beijing, 100101, China}
\affiliation{Institute for Frontiers in Astronomy and Astrophysics,
Beijing Normal University, Beijing 102206, People's Republic of China}
\affiliation{School of Physics and Astronomy, Beijing Normal University No.19, Xinjiekouwai St, Haidian District, Beijing 100875, People's Republic of China}
\email{}
\email{huangbw@na.cas.cn}

\author[0009-0008-9120-8064]{Xi Lin}
\affiliation{Department of Cryptography Science and Technology, Beijing Electronic Science and Technology Institute, Beijing 100070, People's Republic of China}
\email{}

\author[0000-0001-8424-1079]{Kai Xiao}
\affiliation{National Astronomical Observatories, Chinese Academy of Sciences, Chaoyang District, Beijing, 100101, China}
\email{}

\author[0009-0008-1144-4295]{Yiheng Zeng}
\affiliation{Department of Cyber Security, Beijing Electronic Science and Technology Institute, Beijing 100070, People's Republic of China}
\email{}

\begin{abstract}
We examine the photometric calibration of Gaia Data Release 4 (DR4) using recalibrated Landolt $UBVRI$ photometry for 10,886 low-reddening dwarfs with $0.6<G_{\rm BP}-G_{\rm RP}<2.0$. Using a machine-learning approach, we derive transformations between Landolt and Gaia photometry from a control sample with $17<G<17.5$ mag and compare the predicted Gaia magnitudes and colors to the DR4 catalog to quantify magnitude-dependent systematics over $10\leq G\leq18.8$ mag. We place the trends on an absolute scale by anchoring them to synthetic photometry of 51 Hubble Space Telescope spectrophotometric standards computed with the Gaia~DR4 passbands. The $G$-band photometry is remarkably uniform, with a peak-to-peak correction of only 3.1~mmag, whereas $G_{\rm BP}$ and $G_{\rm RP}$ show larger trends (13.9 and 6.0~mmag peak-to-peak). At the faint end, the corrections have opposite signs, reaching $-10.3$ and $+5.0$~mmag at $G=18.8$ mag, respectively. We provide magnitude-dependent corrections for the three Gaia bands and for the independently calibrated colors $G-G_{\rm BP}$ and $G-G_{\rm RP}$ for high-precision photometric applications.
\end{abstract}


\section{Introduction}

Gaia Data Release 4 (DR4; \citealt{GaiaDR4}) has recently been released, based on the first 66 months of observations and providing data for $\sim2.8$ billion sources. In the Gaia Early Data Release 3 (EDR3) era, magnitude-dependent systematic errors persisted despite substantial improvements in the photometric calibration. Using $\sim10^4$ Landolt standard stars and a machine-learning approach, \citet{Yang2021} (hereafter \citetalias{Yang2021}) found systematic trends of up to $\sim10$~mmag with $G$ magnitude in all three bands and in their colors over $10<G<19$ mag, most prominently at the bright and faint ends; synthetic photometry from CALSPEC spectra was then used to anchor absolute corrections. Independently, using the spectroscopy-based stellar color regression (SCR) method \citep{Yuan2015} and 0.8 million stars in common between LAMOST~DR7 and Gaia~EDR3, \citet{Niu2021} derived magnitude-dependent corrections to the $G-G_{\rm RP}$ and $G_{\rm BP}-G_{\rm RP}$ colors over $9.5<G<17.5$ mag.

Relative to EDR3/DR3, DR4 benefits from an almost doubled observing baseline and substantial updates to the photometric pipeline, including improved point- and line-spread function modeling, BP/RP spectral processing, and calibration procedures \citep{Busso2026}. For sources with reliable photometry, the median uncertainties in $G_{\rm BP}$ and $G_{\rm RP}$ decrease by $\sim\sqrt{2}$ with respect to DR3 over $10\lesssim G\lesssim19$ mag, while the $G$-band precision improves by a factor of $\sim2$--3 for $G<13$ mag \citep{GaiaDR4}. 
With the improved precision of Gaia DR4 broadband photometry,
it is important to investigate whether the magnitude-dependent
systematic errors identified in EDR3 persist in DR4.
Even millimagnitude-level systematic errors can affect
high-precision applications of Gaia photometry, such as
flux calibration and measurements of interstellar extinction.

The Landolt $UBVRI$ standard stars of
\citet{ClemLandolt2013,ClemLandolt2016} span a wide range
of magnitudes and are well suited for such an investigation.
Recently, \citet{Huang2026} improved the uniformity of
the Landolt photometry by correcting for field-to-field
zero-point offsets and spatial variations within individual
fields. Using the recalibrated Landolt photometry, we extend
the analysis of \citetalias{Yang2021} to Gaia DR4 and derive
magnitude-dependent corrections to the Gaia magnitudes
and colors over $10\leq G\leq18.8$ mag.

This paper is organized as follows. Section~2 describes the data and methodology. Section~3 presents the results, which are discussed in Section~4. Section~5 summarizes our main conclusions.

\section{Data and method}

We follow the method of \citetalias{Yang2021}, which is
briefly summarized below. We first establish empirical
transformations from Landolt $UBVRI$ photometry to Gaia
magnitudes and colors using a control sample with
$17<G<17.5$ mag. We then apply these transformations
to the full sample and compare the predicted magnitudes
and colors with the corresponding Gaia DR4 catalog values
to derive magnitude-dependent corrections relative to
the control sample. Finally, we use synthetic photometry
computed from CALSPEC spectra with the Gaia DR4 passbands
to anchor the absolute zero points of the correction curves.

We adopt the recalibrated Landolt $UBVRI$ photometry
of \citet{Huang2026}. The recalibration preserves the
overall zero points of the \citet{ClemLandolt2013}
catalog and applies no explicit magnitude-dependent
corrections to the Landolt photometry.
We identify 44,558 Landolt standard stars with mean
photometry in all three Gaia DR4 bands.

Following \citetalias{Yang2021}, we select dwarf stars with high-quality Landolt and Gaia photometry. For Landolt, we require small formal uncertainties ($\sigma_U\leq0.020$ mag, $\sigma_B\leq0.015$ mag, and $\sigma_{V,R,I}\leq0.010$ mag) and low reddening ($0\leq E(B-V)_{\rm SFD}\leq0.12$ mag; \citealt{Schlegel1998}); we further restrict the sample to fields with applied zero-point corrections (\texttt{Cali\_set}$>0$; \citealt{Huang2026}). For Gaia~DR4, we use the archive mean magnitudes\footnote{Unless otherwise stated, Gaia~DR4 magnitudes refer to the archive values based on the preliminary v3.4 zero points \citep[][Section~5.4.2]{Busso2026}.} and require positive fluxes and reliable photometry in all three bands ($G,G_{\rm BP},G_{\rm RP}>5$ mag), with both $G$ and $G_{\rm BP}-G_{\rm RP}$ taken from the all-source photometric pipeline. To exclude sources with poor Gaia photometry, we require $(I_{\rm BP}+I_{\rm RP})/I_G<1.27+0.04C_0+0.04C_0^2$, where $C_0=(G_{\rm BP}-G_{\rm RP})_0$ is the intrinsic Gaia color. Following \citet{Xu2022}, we select dwarf stars satisfying $M_{G,0}>-C_0^2+6.5C_0-1.8$, where $M_{G,0}$ is the extinction-corrected absolute $G$ magnitude. We adopt a reddening coefficient of 1.261 for $G_{\rm BP}-G_{\rm RP}$ \citep{Zhang2023} and an extinction coefficient of 2.5 for $G$, both relative to $E(B-V)_{\rm SFD}$. Finally, restricting to $0.6<G_{\rm BP}-G_{\rm RP}<2.0$ mag yields 10,886 stars for deriving magnitude-dependent corrections.

As in \citetalias{Yang2021}, we define a control sample with $17<G<17.5$ mag and tighter Landolt uncertainty cuts ($\sigma_U\leq0.010$ mag and $\sigma_{B,V,R,I}\leq0.005$ mag) to establish empirical transformations between Landolt and Gaia photometry. The control sample contains 1,145 stars, of which 1,031 are used for training and 114 are withheld for validation. The median photometric uncertainties for this sample are 3.6, 2.9, 1.9, 1.6, and 1.9~mmag in $U,B,V,R,I$, and 4.2, 10.7, and 5.2~mmag in $G$, $G_{\rm BP}$, and $G_{\rm RP}$, respectively. 

We use five multilayer perceptrons (MLPs) with a 4-128-64-32-8-1 architecture, similar to that adopted in \citetalias{Yang2021}. All five MLPs take the four observed Landolt colors $U-B$, $B-V$, $V-R$, and $R-I$ as inputs. The outputs of the five MLPs are $G-A$, $G_{\rm BP}-A$, $G_{\rm RP}-A$, $G-G_{\rm BP}$, and $G-G_{\rm RP}$, respectively, where $A=(B+V+R)/3$. After an initial fit, we apply $3\sigma$ clipping to the training residuals and retrain the networks from scratch on the remaining stars.

As in \citetalias{Yang2021}, we compute synthetic $G$, $G_{\rm BP}$, and $G_{\rm RP}$ magnitudes from CALSPEC spectra \citep{Bohlin2020,Elms2024} using the Gaia~DR4 v3.5 passbands and the corresponding Vega zero points \citep{Evans2026,Montegriffo2026,Busso2026}. We select 51 spectrophotometric standards with reliable Gaia photometry (unique matches within $1\arcsec$), at least one valid synthetic magnitude, $G>10$ mag, and $G_{\rm BP}-G_{\rm RP}>-0.3$ mag; these syntheses anchor the absolute zero points of our correction curves.

\section{Results}

\begin{figure*}
\centering
\includegraphics[width=0.9\linewidth]{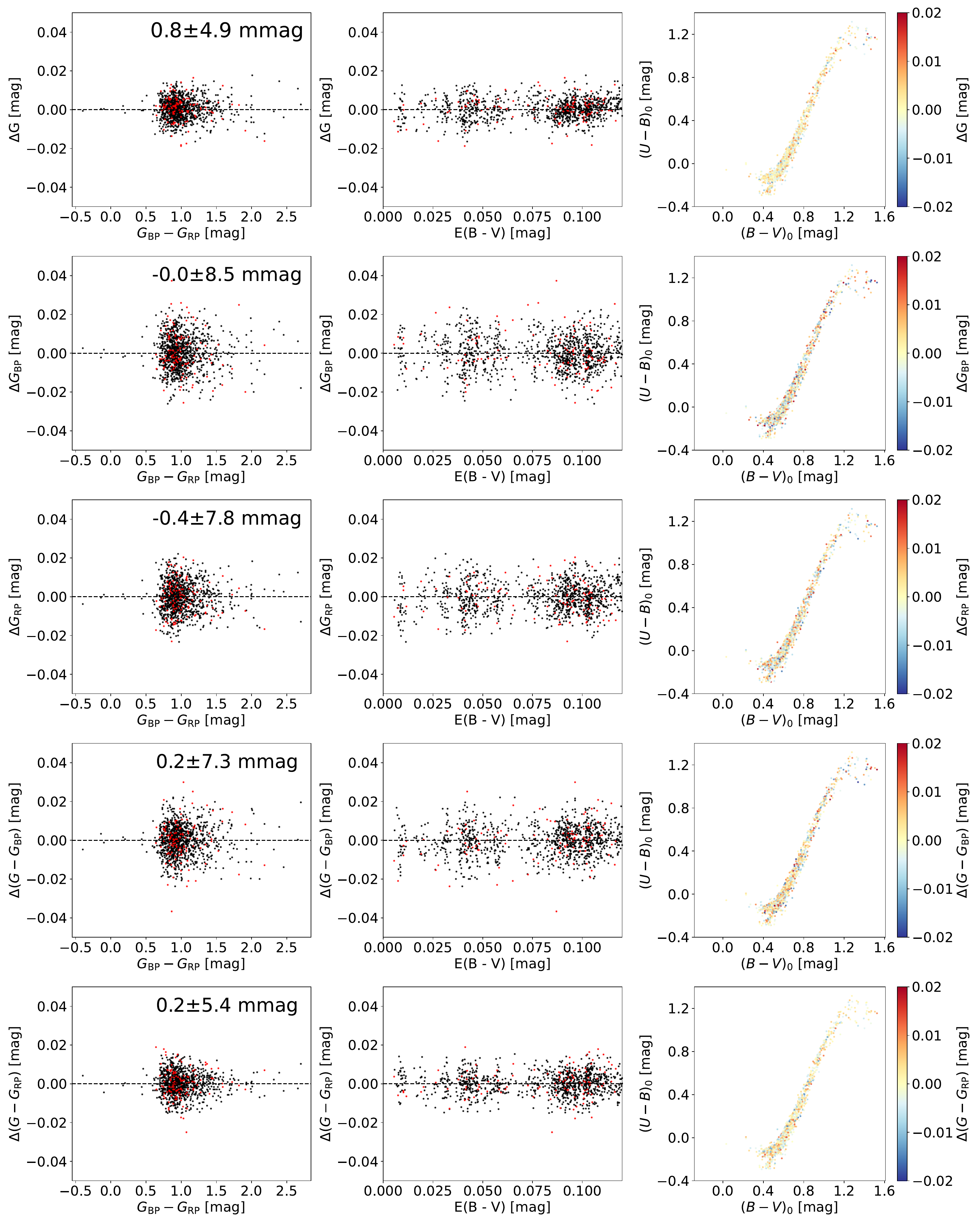}
\caption{Residuals in the reference-magnitude interval for the five network outputs listed at left. The first two columns show the final training set (black) and withheld stars (red) as a function of observed Gaia color and SFD reddening. For the combined sample, the median residual and the $1\sigma$ width from a Gaussian fit to the residual distribution are marked in the left panels. The last column shows training stars in the dereddened Landolt color--color plane, colored by residual. As in \citetalias{Yang2021}, we adopt the reddening coefficients of 0.884 and 0.708 for $B-V$ and $U-B$, respectively, from \citet{Schlafly2011}. The networks use observed colors. \label{f:fig1}}
\end{figure*}

\begin{figure*}
\centering
\includegraphics[width=\linewidth]{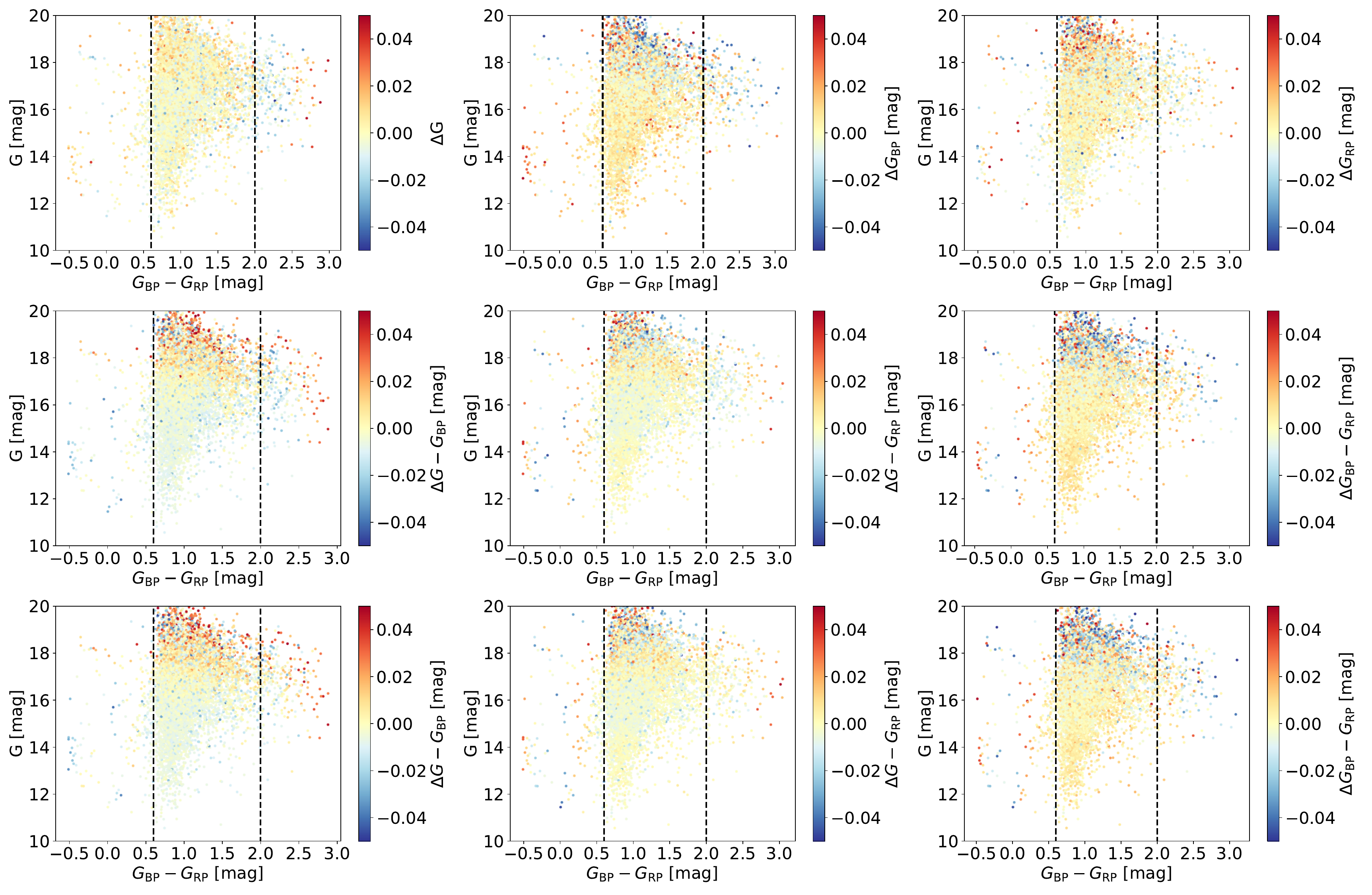}
\caption{DR4 residuals in the observed color--magnitude diagram. The rows show magnitude residuals (top), color residuals formed by differencing the magnitude residuals (middle), and residuals predicted by the two color models (bottom). Each panel includes only stars with $|\mathrm{residual}|\leq0.05$~mag. The dashed lines mark the adopted color limits of 0.6 and 2.0~mag.\label{f:fig2}}
\end{figure*}

\begin{figure*}
\centering
\includegraphics[width=\linewidth]{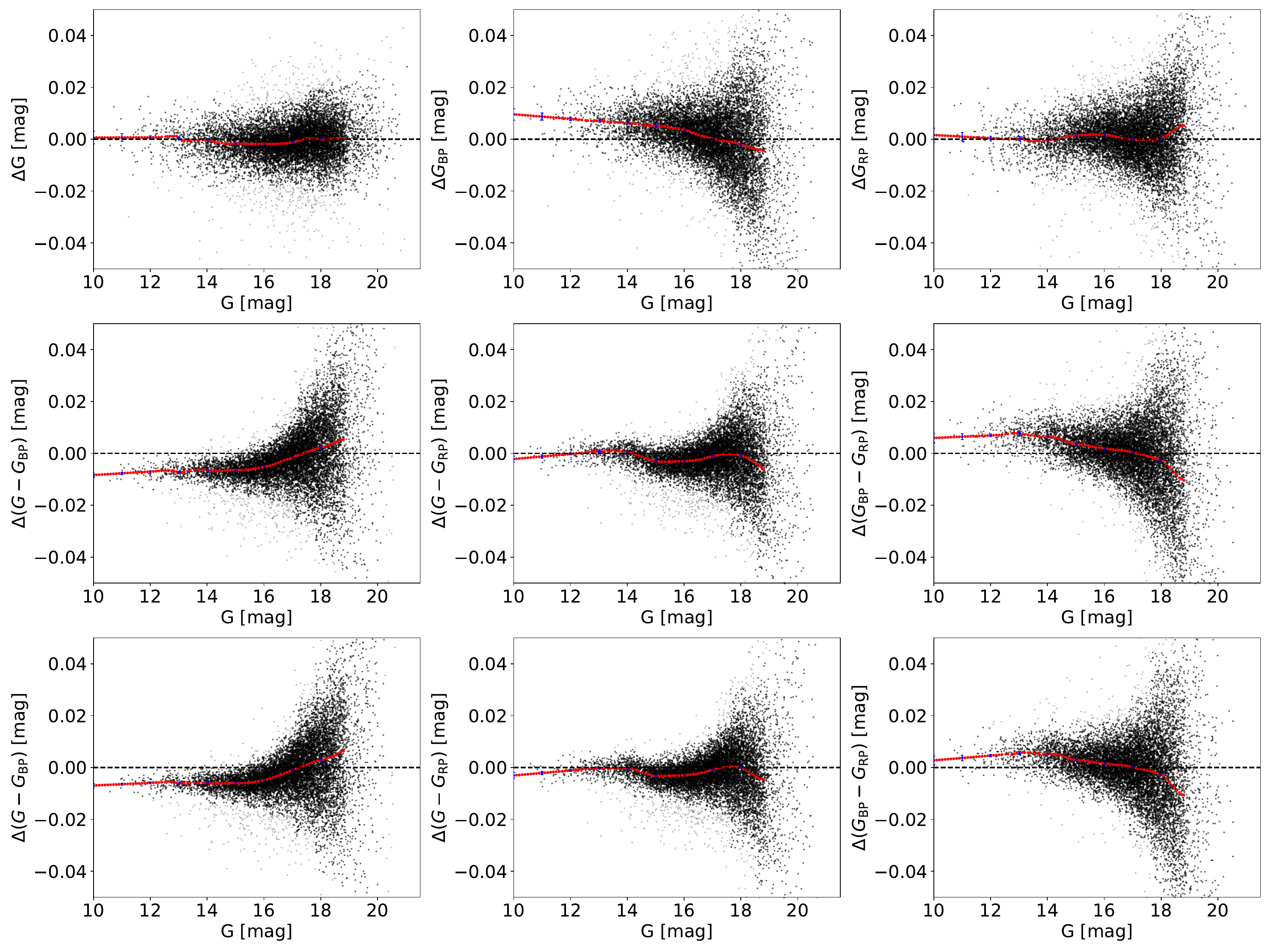}
\caption{Residuals versus $G$ magnitude for the 10,886 stars with $0.6<G_{\rm BP}-G_{\rm RP}<2.0$ mag. The panels follow the order of Figure~\ref{f:fig2}. Gray points show the full sample. Black points denote stars within $3\sigma$ of the mean of a Gaussian fit to the residuals in each magnitude bin. At the bright end, we fit a straight line over $10<G<13$ mag and evaluate it at $10.0\leq G\leq12.4$ mag. For sliding windows centered from $G=12.5$ to 18.9~mag, we adopt the median $G$ and median residual of the retained stars in each 0.5~mag window, stepping the center by 0.1~mag. Red points show the combined trend after locally weighted regression (smoothing fraction 0.08; ten robustness iterations). Blue error bars show the standard deviation of 500 bootstrap realizations obtained by resampling the retained stars with replacement and refitting.\label{f:fig3}}
\end{figure*}

\begin{figure*}
\centering
\includegraphics[width=\linewidth]{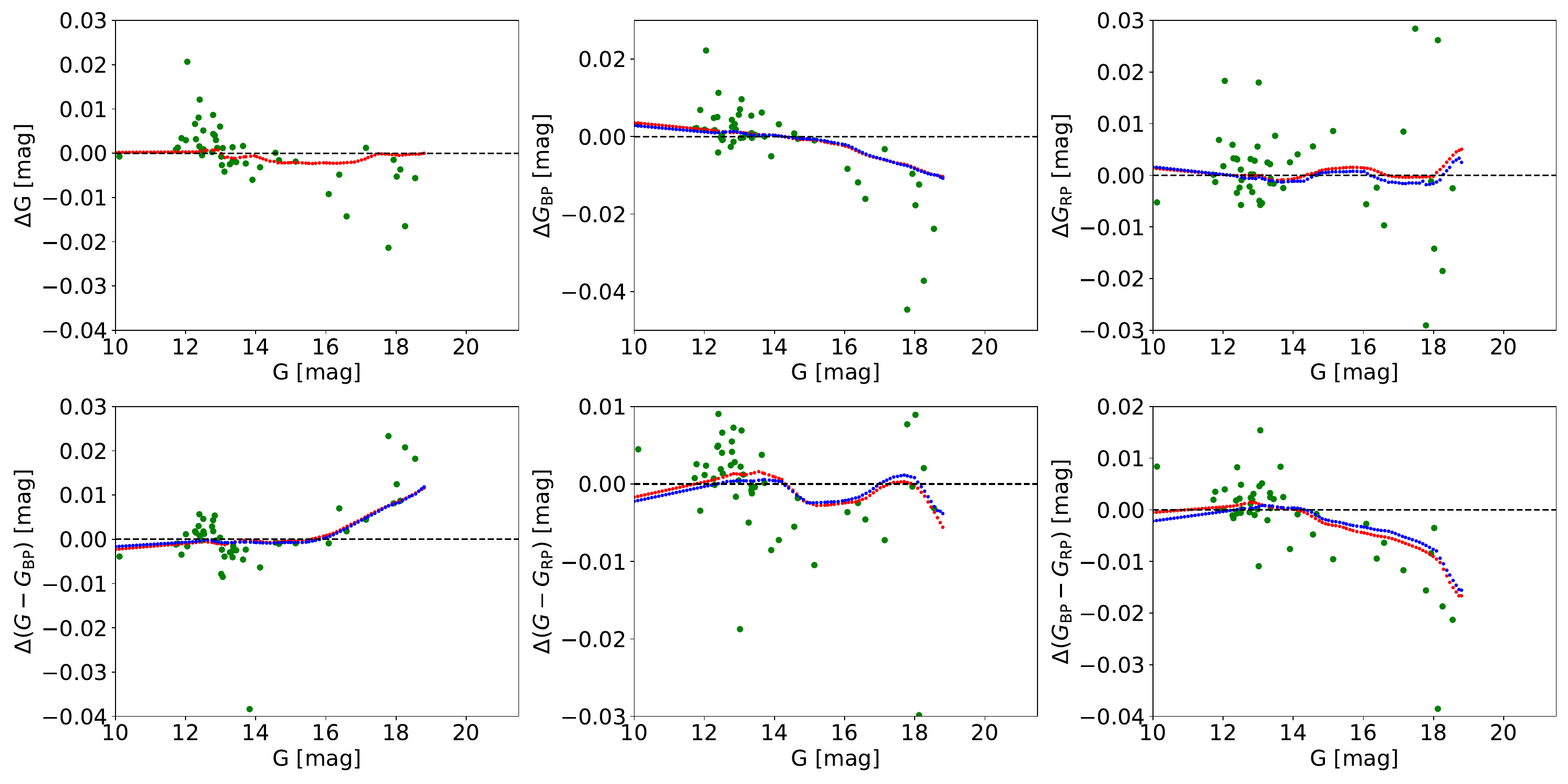}
\caption{CALSPEC-anchored DR4 calibration curves for magnitudes (top) and colors (bottom), evaluated at the same magnitude nodes as the corresponding relative trends. Green points show synthetic-minus-catalogue residuals for the 51 CALSPEC standards. Red points trace the magnitude-model estimates. Blue points trace the color-model estimates (combined with the $G$ model in the BP and RP panels). The additive shift applied to each curve is determined from its matched standards.\label{f:fig4}}
\end{figure*}

\begin{figure}[!htb]
\centering
\includegraphics[width=\columnwidth]{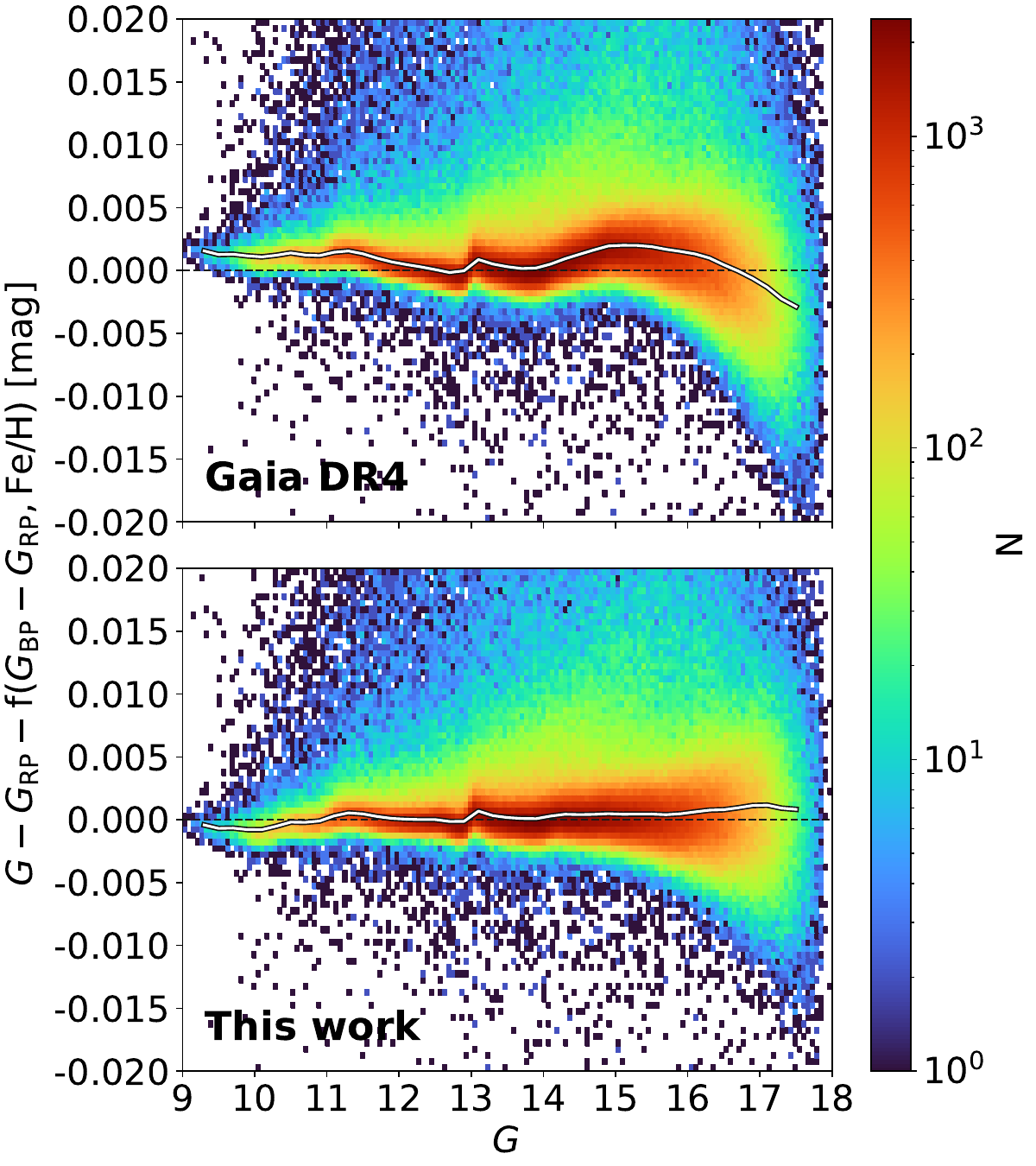}
\caption{Two-dimensional histograms of the observed-minus-predicted dereddened $G-G_{\rm RP}$ color for the Gaia~DR4--LAMOST~DR12 sample, shown as a function of the archive $G$ magnitude. Predictions are based on the LAMOST spectroscopic metallicity and the dereddened $G_{\rm BP}-G_{\rm RP}$ color. The top panel uses the uncorrected Gaia~DR4 archive photometry, whereas the bottom panel applies the color corrections derived here. White curves show the median residuals in 0.2~mag bins, and dashed lines mark zero residual. The logarithmic color scale indicates the number of stars per histogram cell.\label{f:fig5}}
\end{figure}

Figure~\ref{f:fig1} shows the residual distributions for the training and validation samples of the five MLPs, where residuals are defined as model predictions minus the corresponding Gaia~DR4 catalog magnitudes or colors. We find no obvious systematic trends with $G_{\rm BP}-G_{\rm RP}$ or SFD reddening, nor any clear structure in the $(U-B)_0$--$(B-V)_0$ plane; given the metallicity sensitivity of dwarf stars in this diagram, this indicates that metallicity effects are largely absorbed by the models. 
Note that the residual standard deviations are 4.9, 8.5, 7.8, 7.3, and 5.4~mmag for $G$, $G_{\rm BP}$, $G_{\rm RP}$, $G-G_{\rm BP}$, and $G-G_{\rm RP}$, respectively, substantially smaller than the corresponding values of
8.5, 12.7, 11.9, 10.1, and 7.9~mmag in
\citetalias{Yang2021}. The reduced scatter may be attributed to the smaller systematic errors and improved precision of Gaia~DR4 photometry, as well as the reduced systematic errors in the Landolt photometry following the recalibration by \citet{Huang2026}. These results suggest that Gaia~DR4 magnitudes and colors can be recovered from Landolt photometry to a precision better than 10~mmag, including measurement uncertainties.

Figure~\ref{f:fig2} shows the residuals of the predicted Gaia magnitudes and colors as a function of $G$ and $G_{\rm BP}-G_{\rm RP}$. Within the adopted limits (dashed lines; $0.6<G_{\rm BP}-G_{\rm RP}<2.0$ mag), none of the panels shows an obvious color dependence, consistent with Figure~5.15 of \citet{Busso2026}. We therefore restrict the following analysis to this color range and derive correction curves as a function of $G$ magnitude.

Figure~\ref{f:fig3} presents the relative calibration curves for the Gaia~DR4 magnitudes and colors as a function of $G$. At $G\simeq12$, 13, 14, 16, and 18~mag, the bootstrap uncertainties are $(0.6, 0.6, 0.3, 0.1, 0.2)$, $(0.6, 0.5, 0.4, 0.2, 0.4)$, and $(0.7, 0.8, 0.4, 0.2, 0.4)$~mmag for $G$, $G_{\rm BP}$, and $G_{\rm RP}$, respectively. For the colors $G-G_{\rm BP}$, $G-G_{\rm RP}$, and $G_{\rm BP}-G_{\rm RP}$ inferred from the magnitude models (middle panels), the corresponding uncertainties are $(0.2, 0.2, 0.2, 0.1, 0.3)$, $(0.3, 0.3, 0.2, 0.1, 0.3)$, and $(0.5, 0.5, 0.3, 0.2, 0.5)$~mmag, while those from the color models (bottom panels) are $(0.2, 0.3, 0.1, 0.1, 0.4)$, $(0.3, 0.3, 0.1, 0.1, 0.3)$, and $(0.4, 0.5, 0.3, 0.2, 0.5)$~mmag. From $G=18$ to 18.8, the relative correction changes by only $+0.4$~mmag in $G$, compared to $-2.3$ and $+5.2$~mmag in $G_{\rm BP}$ and $G_{\rm RP}$, respectively. The larger faint-end trends in $G_{\rm BP}$ and $G_{\rm RP}$ may reflect residual background-estimation errors in the BP/RP spectra, whose integrated fluxes are more sensitive to such effects than the profile-fit $G$-band fluxes \citep{Busso2026}.

The correction curves derived above are defined relative to the control sample at $17<G<17.5$ mag. We place them on an absolute scale by computing synthetic $G$, $G_{\rm BP}$, and $G_{\rm RP}$ magnitudes for the CALSPEC standards using the Gaia~DR4 passbands, following \citet{GaiaSynthetic2023} and adopting the corresponding Vega zero points \citep[Table~5.1]{GaiaDR4Doc}. For the 51 standards, the mean offsets (synthetic minus catalog) are $-0.3$, $-1.9$, and $+0.8$~mmag in $G$, $G_{\rm BP}$, and $G_{\rm RP}$, respectively. We therefore shift the five relative correction curves by $-0.43$, $-6.01$, $-0.24$, $+5.26$, and $+0.80$~mmag for $G$, $G_{\rm BP}$, $G_{\rm RP}$, $G-G_{\rm BP}$, and $G-G_{\rm RP}$, respectively. The resulting absolute correction curves are shown in Figure~\ref{f:fig4}; the MLP-based corrections (red lines in the upper panels and blue lines in the lower-left and lower-middle panels) are listed in Table~1. Corrections from different MLPs (red and blue dotted lines in Figure~\ref{f:fig4}) agree over most of the magnitude range, with a typical difference of $\sim$0.3~mmag.

\section{Discussion}

The $G$-band correction varies by only 3.1~mmag across the full magnitude range. The $G_{\rm RP}$ correction remains small to $G\sim18$ mag, whereas the $G_{\rm BP}$ correction becomes progressively more negative at $G\gtrsim16$ mag. This behavior is consistent with \citet{Fabricius2026}, who found larger discrepancies between catalog magnitudes and those obtained by integrating Gaia BP/RP (XP) spectra for sources fainter than $G=16$ mag, most notably in $G_{\rm BP}$ for red sources. The enhanced faint-end trends may also reflect the restricted magnitude range of the Gaia~DR4 internal calibrators, which were mainly selected over $5<G<17$ mag \citep[][Sections~5.3.5.2 and 5.4.1]{Busso2026}, underscoring the need for external validation at fainter magnitudes using Landolt standards.

As an external check, we follow \citetalias{Yang2021} and analyze 797,127 stars in common between Gaia~DR4 and LAMOST~DR12, restricting to low reddening ($E(B-V)_{\rm SFD}<0.03$ mag), $9\leq G<18$ mag, $0.6\leq(G_{\rm BP}-G_{\rm RP})_0\leq1.5$ mag, and $-2.5\leq[\mathrm{Fe/H}]\leq0.5$. When multiple LAMOST spectra are available, we retain the one with the highest $g$-band signal-to-noise ratio and require $\mathrm{S/N}_g>20$. For the calibration fit, we further select stars with $13.5\leq G<14.0$ mag, apply a RUWE cut ($<1.4$), and screen the BP/RP flux-excess factor ($3\sigma$ upper limit) using criteria similar to \citet{Xu2022}. Using the resulting 70,857 stars after $3\sigma$ clipping, we fit $(G-G_{\rm RP})_0=f\big((G_{\rm BP}-G_{\rm RP})_0,[\mathrm{Fe/H}]\big)$, adopting separate bivariate polynomials for dwarfs ($\log g>3.5$) and giants ($\log g\leq3.5$) based on the LAMOST spectroscopic $\log g$ and $[\mathrm{Fe/H}]$.

Figure~\ref{f:fig5} displays the observed-minus-predicted $(G-G_{\rm RP})_0$ residuals versus the original Gaia~DR4 $G$ magnitude. In the top panel, both colors are taken directly from the archive photometry. In the bottom panel, we first apply the magnitude-dependent correction to $(G_{\rm BP}-G_{\rm RP})_0$, use the corrected color to predict $(G-G_{\rm RP})_0$ from the same polynomial, and then add the $G-G_{\rm RP}$ correction to the observed color before forming the residual. The uncorrected median residual shows a broad maximum at $G\simeq15$ mag and decreases toward the faint end. After applying the corrections, the medians are closer to zero, particularly at faint magnitudes, although a small feature near $G\simeq13$ mag remains. Over the magnitude bins common to the two curves, the peak-to-peak variation of the medians decreases from 4.88 to 1.95~mmag.

\section{Summary}

Following \citetalias{Yang2021}, we validate Gaia~DR4 photometry using recalibrated Landolt $UBVRI$ measurements for 10,886 carefully selected standard stars. We use five MLP networks to transform the Landolt photometry into Gaia magnitudes and colors and compare the predictions with the DR4 catalog values.

We find that the DR4 $G$ band is highly uniform, with a peak-to-peak variation of only 3.1~mmag in the required correction. In contrast, $G_{\rm BP}$ and $G_{\rm RP}$ exhibit residual magnitude-dependent systematics, most strongly at the faint end, with peak-to-peak variations of 13.9 and 6.0~mmag, respectively. The slight discontinuity at $G\simeq13$~mag reported in \citetalias{Yang2021} remains visible in the correction curves of all three bands, most prominently in $G$, where it is likely associated with the window class transition in Gaia's astrometric field \citep{Montegriffo2026}. The directly fitted $G-G_{\rm BP}$ and $G-G_{\rm RP}$ color corrections vary by 13.5 and 5.0~mmag. Within $0.6<G_{\rm BP}-G_{\rm RP}<2.0$ mag, we find no obvious color dependence. Using synthetic photometry of 51 CALSPEC spectrophotometric standards computed with the Gaia~DR4 passbands, we place the corrections on an absolute scale. The resulting correction curves are shown in Figure~\ref{f:fig4} and tabulated in Table~\ref{table:tab1} over $10\leq G\leq18.8$ mag.

The corrected Gaia DR4 photometry provides an absolute reference for the photometric calibration of large-scale surveys and enables high-precision measurements of interstellar extinction.

\begin{acknowledgments}
L.Y. was supported by the Beijing Natural Science Foundation (Grant No.1264072).
H.Y. was supported by the National Key Basic R\&D Program of China (2024YFA1611601, 2024YFA1611901) and the National Natural Science Foundation of China (NSFC; 12222301, 12173007).
B.H. was supported by NSFC 124B2055 and the Postdoctoral Fellowship Program of the CPSF (GZB20260765).
K.X. was supported by NSFC Grant 12403024.
This work has made use of data from the European Space Agency (ESA) mission Gaia, processed by the Gaia Data Processing and Analysis Consortium (DPAC). Funding for DPAC has been provided by national institutions, in particular those participating in the Gaia Multilateral Agreement. We acknowledge the use of the CALSPEC stellar flux standards maintained by the Space Telescope Science Institute and of the recalibrated Landolt photometry distributed by the BEST project.

\end{acknowledgments}

\startlongtable
\begin{deluxetable*}{rrrrrr|rrrrrr}
\tabletypesize{\footnotesize}
\tablewidth{0pt}
\tablecaption{Additive corrections to Gaia DR4 magnitudes and colors\label{table:tab1}}
\tablehead{\colhead{$G$} & \colhead{$\Delta G$} & \colhead{$\Delta G_{\rm BP}$} & \colhead{$\Delta G_{\rm RP}$} & \colhead{$\Delta(G-G_{\rm BP})$} & \colhead{$\Delta(G-G_{\rm RP})$} &
\colhead{$G$} & \colhead{$\Delta G$} & \colhead{$\Delta G_{\rm BP}$} & \colhead{$\Delta G_{\rm RP}$} & \colhead{$\Delta(G-G_{\rm BP})$} & \colhead{$\Delta(G-G_{\rm RP})$}}
\startdata
10.0 & 0.2 & 3.6 & 1.4 & $-1.7$ & $-2.2$ & 15.3 & $-2.2$ & $-1.1$ & 1.4 & $-0.7$ & $-2.4$ \\
10.4 & 0.2 & 3.2 & 1.1 & $-1.5$ & $-1.9$ & 15.4 & $-2.2$ & $-1.3$ & 1.4 & $-0.7$ & $-2.4$ \\
10.8 & 0.2 & 2.9 & 0.9 & $-1.3$ & $-1.5$ & 15.5 & $-2.3$ & $-1.5$ & 1.5 & $-0.6$ & $-2.3$ \\
11.2 & 0.2 & 2.5 & 0.6 & $-1.1$ & $-1.1$ & 15.6 & $-2.3$ & $-1.7$ & 1.5 & $-0.4$ & $-2.3$ \\
11.6 & 0.3 & 2.2 & 0.4 & $-0.9$ & $-0.7$ & 15.7 & $-2.3$ & $-1.8$ & 1.6 & $-0.3$ & $-2.3$ \\
12.0 & 0.3 & 1.8 & 0.1 & $-0.7$ & $-0.3$ & 15.8 & $-2.2$ & $-2.0$ & 1.5 & $-0.1$ & $-2.3$ \\
12.4 & 0.4 & 1.4 & 0.0 & $-0.4$ & 0.0 & 15.9 & $-2.2$ & $-2.2$ & 1.5 & 0.1 & $-2.2$ \\
12.5 & 0.5 & 1.3 & 0.0 & $-0.3$ & 0.2 & 16.0 & $-2.2$ & $-2.4$ & 1.4 & 0.3 & $-2.1$ \\
12.6 & 0.6 & 1.2 & 0.0 & $-0.1$ & 0.3 & 16.1 & $-2.2$ & $-2.7$ & 1.4 & 0.6 & $-2.1$ \\
12.7 & 0.7 & 1.1 & 0.0 & $-0.2$ & 0.3 & 16.2 & $-2.3$ & $-3.1$ & 1.2 & 1.0 & $-1.9$ \\
12.8 & 0.7 & 1.1 & 0.0 & $-0.4$ & 0.3 & 16.3 & $-2.3$ & $-3.5$ & 1.0 & 1.4 & $-1.8$ \\
12.9 & 0.7 & 1.1 & $-0.1$ & $-0.6$ & 0.4 & 16.4 & $-2.3$ & $-3.9$ & 0.8 & 1.7 & $-1.7$ \\
13.0 & 0.1 & 1.1 & $-0.1$ & $-0.7$ & 0.4 & 16.5 & $-2.2$ & $-4.3$ & 0.5 & 2.1 & $-1.5$ \\
13.1 & $-0.9$ & 1.0 & 0.0 & $-0.8$ & 0.4 & 16.6 & $-2.1$ & $-4.7$ & 0.2 & 2.5 & $-1.2$ \\
13.2 & $-0.9$ & 0.9 & $-0.5$ & $-0.7$ & 0.4 & 16.7 & $-2.1$ & $-5.0$ & 0.0 & 3.0 & $-1.0$ \\
13.3 & $-1.1$ & 0.7 & $-0.7$ & $-0.7$ & 0.4 & 16.8 & $-2.0$ & $-5.2$ & $-0.2$ & 3.4 & $-0.7$ \\
13.4 & $-1.2$ & 0.6 & $-1.0$ & $-0.7$ & 0.4 & 16.9 & $-1.8$ & $-5.5$ & $-0.2$ & 3.8 & $-0.3$ \\
13.5 & $-1.0$ & 0.5 & $-1.0$ & $-0.7$ & 0.4 & 17.0 & $-1.6$ & $-5.7$ & $-0.3$ & 4.2 & 0.0 \\
13.6 & $-0.9$ & 0.5 & $-0.9$ & $-0.6$ & 0.5 & 17.1 & $-1.4$ & $-5.9$ & $-0.4$ & 4.7 & 0.3 \\
13.7 & $-0.8$ & 0.5 & $-0.9$ & $-0.6$ & 0.6 & 17.2 & $-1.0$ & $-6.2$ & $-0.4$ & 5.1 & 0.5 \\
13.8 & $-0.7$ & 0.4 & $-0.8$ & $-0.6$ & 0.5 & 17.3 & $-0.7$ & $-6.4$ & $-0.4$ & 5.5 & 0.7 \\
13.9 & $-0.7$ & 0.4 & $-0.8$ & $-0.7$ & 0.5 & 17.4 & $-0.4$ & $-6.6$ & $-0.3$ & 5.9 & 0.9 \\
14.0 & $-0.7$ & 0.3 & $-0.7$ & $-0.7$ & 0.4 & 17.5 & $-0.2$ & $-6.8$ & $-0.3$ & 6.3 & 1.0 \\
14.1 & $-1.0$ & 0.2 & $-0.5$ & $-0.8$ & 0.4 & 17.6 & $-0.2$ & $-7.0$ & $-0.3$ & 6.8 & 1.1 \\
14.2 & $-1.3$ & 0.1 & $-0.4$ & $-0.8$ & 0.3 & 17.7 & $-0.2$ & $-7.1$ & $-0.3$ & 7.2 & 1.1 \\
14.3 & $-1.5$ & $-0.1$ & $-0.1$ & $-0.9$ & $-0.2$ & 17.8 & $-0.2$ & $-7.4$ & $-0.3$ & 7.6 & 1.0 \\
14.4 & $-1.8$ & $-0.3$ & 0.2 & $-0.9$ & $-0.5$ & 17.9 & $-0.3$ & $-7.7$ & $-0.3$ & 7.9 & 0.9 \\
14.5 & $-1.8$ & $-0.4$ & 0.3 & $-0.8$ & $-0.9$ & 18.0 & $-0.4$ & $-8.1$ & $-0.1$ & 8.1 & 0.8 \\
14.6 & $-2.1$ & $-0.6$ & 0.4 & $-0.8$ & $-1.3$ & 18.1 & $-0.5$ & $-8.4$ & 0.6 & 8.3 & 0.2 \\
14.7 & $-2.2$ & $-0.7$ & 0.7 & $-0.8$ & $-1.7$ & 18.2 & $-0.4$ & $-8.8$ & 1.2 & 8.8 & $-0.4$ \\
14.8 & $-2.2$ & $-0.8$ & 0.9 & $-0.7$ & $-1.9$ & 18.3 & $-0.3$ & $-9.1$ & 1.9 & 9.2 & $-1.1$ \\
14.9 & $-2.2$ & $-0.8$ & 1.1 & $-0.7$ & $-2.3$ & 18.4 & $-0.2$ & $-9.5$ & 2.7 & 9.7 & $-1.8$ \\
15.0 & $-2.1$ & $-0.8$ & 1.2 & $-0.7$ & $-2.4$ & 18.5 & $-0.2$ & $-9.7$ & 3.5 & 10.0 & $-2.5$ \\
15.1 & $-2.1$ & $-0.8$ & 1.3 & $-0.7$ & $-2.4$ & 18.6 & $-0.2$ & $-10.0$ & 4.2 & 10.5 & $-3.2$ \\
15.2 & $-2.1$ & $-0.9$ & 1.3 & $-0.7$ & $-2.4$ & 18.7 & $-0.2$ & $-10.2$ & 4.7 & 11.2 & $-3.5$ \\
\multicolumn{6}{r|}{} & 18.8 & 0.0 & $-10.3$ & 5.0 & 11.8 & $-3.8$
\enddata
\tablecomments{$G$ is the archive magnitude in mag. All five corrections are in mmag and include the CALSPEC zero-point shifts.}
\end{deluxetable*}

\end{document}